# The Rubin Observatory and the emerging moral economy of data abundance

Anissa Tanweer, Will Sutherland, Federica B. Bianco, Jana Diesner, Jarita Holbrook, Kathryn V. Johnston, Johan H. Knapen, Erin Leahey, J.L. Sokoloski, Andrew Sturner, Christopher Theissen, Lois Trautvetter, Joaquin Vieira

**Abstract:** The Vera C. Rubin Observatory's Legacy Survey of Space and Time (LSST) provides an unprecedented window onto the universe. This should not be seen merely as a technical achievement, but a *socio*technical one. Rubin LSST embodies a shift in astronomy's moral economy from competitive, exclusive telescope access to large datasets made available to thousands of astronomers simultaneously. This era of data abundance is heralded for its potential to democratize science, but that outcome is not preordained. We describe policies, practices, and infrastructures intended to broaden the accessibility and usability of Rubin LSST data, and highlight concerns that these efforts may yet not be sufficient for leveling the scientific playing field. Rubin LSST offers lessons across disciplines for managing science's moral economy in the age of data abundance.

After two decades of planning and preparation, the NSF-DOE Vera C. Rubin Observatory recently released its first images to the public. With unprecedented clarity and comprehensiveness, these images open a panoramic window onto a universe teeming with stars, galaxies, nebulae, and asteroids. So far, the story of the Rubin Observatory has focused on the engineering marvels and technical specifications that produced these stunning images.[1,2] The observatory will use the largest digital camera ever built to produce images so wide and so detailed that it would take a high-definition screen the size of a basketball court to display a single image at full resolution. Rubin will stitch thousands of these images together to construct a map of the entire night sky as seen from the southern hemisphere, and then reproduce that map hundreds of times over the course of ten years to create a high-definition time-lapse video of the cosmos near and far. The resulting Legacy Survey of Space and Time (LSST) will include more astronomical objects than any other sky survey in history (40 billion) in one of the most voluminous scientific datasets on record (several hundred petabytes after processing).

These undeniably impressive feats deserve the superlatives attached to them. But scientific advances are never just technical; they are sociotechnical—inextricably tied to a concomitant and emergent ordering of social arrangements.[3] As a team of social scientists and astronomers committed to looking at Rubin LSST from a sociotechnical perspective, we hold that interventions into scientific policy, organization, and ethics in this era of data abundance deserve attention and care alongside its celebrated technical accomplishments. With this as our starting point, we highlight the concerns and complexities we should be attending to as Rubin LSST plays out over the next decade, so that the scientific community may learn from its outcomes and work toward a more democratized science.

One helpful way to think about this is through an exploration of astrophysics’ moral economy. The notion of moral economy puts forward two concerns for consideration: an economy in which resources are developed and exchanged, and the moral reasoning by which people form expectations and make decisions about proper distribution of those resources. The term has been applied frequently in the history and sociology of science[4–10] to explore normative expectations within a field, particularly when they come into contention along generational, epistemic, disciplinary, or institutional lines. The moral economy of modern astronomy has historically been oriented around telescope access. This underwent paradigm shifts in the twentieth century as governments increasingly provisioned publicly funded telescopes[8] and digitization reduced barriers to data sharing,[11] leading to an explosion in digital data archives that have been a boon to astronomy.[12–15] Nonetheless, most astronomy data continued to be produced through fierce competition for precious observing time on over-subscribed telescopes that gave individual scientists and small teams periods of exclusive access to a specific bit of data.

But modern sky surveys like Rubin LSST are flipping the model of small teams with privileged access on its head. A sky survey is essentially a “celestial census”[16] capturing everything that can be seen in a wide expanse of the night sky rather than focusing narrowly on specifically chosen objects. As sky surveys get larger and more comprehensive, astronomical data are increasingly abundant and made broadly available to large swaths of scientists concurrently addressing a wide range of research questions. And Rubin LSST is—for now at least—the high water mark of that trend.

Rubin LSST produces “alerts”—notifications of changes in celestial objects—that are made available to anyone in the world nearly immediately, within a minute of an image being taken. The survey’s composite images and object catalogs, however, will undergo extensive processing and be released all at once on an annual basis to a huge group of astronomers that includes every scientist in the United States (the country that funded the telescope) and Chile (the country in which the telescope is located), along with more than two thousand international scientists at institutions that have made in-kind contributions to the project’s development. Thus, these Rubin LSST datasets will initially be made accessible simultaneously to a very significant swath of the scientific community that, by our calculations, includes somewhere between one quarter and one half of all the world’s astronomers—none of whom will have a period of *exclusive* access to the data. And, like most astronomy data, the proprietary period for Rubin LSST data products will eventually end, in this case becoming “world public” after a period of two years.

To give just one example of how Rubin LSST is scrambling the moral economy of astronomy, consider the study of Type Ia supernovae (SNIa). These objects are particularly useful to cosmology because their luminosity can be calibrated and treated as “standard candles,” which allows their distance to be accurately measured. Combining those distance measurements with the measurements of redshift (the speed at which they travel away from us) from a few dozen SNIa supernovae led to the Nobel Prize-winning finding that the universe’s expansion is accelerating under the influence of dark energy.[17,18] Supernovae in general can be identified through standard photometric images, and many have been found through prior surveys in the optical wavelengths. But accurately differentiating Type Ia’s from other supernovae and measuring their redshift has required follow-up observations with spectroscopic instruments. Because supernovae are transient phenomena that can only be observed in a narrow window of time (and the most effective observations are within a few weeks of discovery), these follow-up observations can be difficult to arrange. They historically have been led by tightly knit groups of collaborators who painstakingly coordinate observations across a network of the most powerful telescopes in the world[19]—and these teams typically have exclusive access to their data during a proprietary period in which they can publish findings before other scientists gain access. In this way, astrophysicists have identified and measured a few thousand Type Ia supernovae to date. Rubin LSST, however, is expected to capture *millions* of supernova explosions over the course of the next decade, including one million Type Ia’s. This anticipated bounty is contributing to significant developments in the sociotechnical infrastructure at the basis of supernova studies.

This is because there will be far too many discoveries to follow up on all of them, and many will be too faint for spectroscopy with existing telescopes altogether. Making decisions about which candidates to follow up, and then coordinating time on spectroscopic instruments to do those follow up observations, presents a major organizational challenge. In response to the dramatic uptick in requests for follow-up observations of supernovae and other transient phenomena, more telescopes are currently transitioning over to “queue-based” observing and automated scheduling.[20,21] This means that instead of assigning a block of time to a researcher to organize the pursuit of their targets, observation requests from many different programs are pooled together and executed opportunistically based on which requests best match the current atmospheric conditions and positioning of stellar objects at any given moment. This improves efficiency and opens more observing windows within the lifetime of transient phenomena like supernovae, leading to a larger number of objects that receive follow-up. Astronomers are also developing alternative methods for studying Type Ia supernovae with images from Rubin *without* follow-up spectroscopy,[22–24] using the shape and color evolution of supernovae to identify likely Type Ia candidates and the colors of the host galaxy to measure redshift. These measurements are less accurate than those obtained from spectroscopy, but if the entire Rubin LSST sample can be used instead of only a small fraction that received spectroscopic follow-up, the overall accuracy may rival or exceed what was previously achievable from smaller but highly curated datasets. This means the hard-won competitive advantages that came from being part of a small, well-connected team with access to scarce telescope time and proprietary data are giving way to a new era in which discoveries about the cosmos may increasingly emerge from analysis of a shared dataset available to many astronomers simultaneously.

In line with broader prognostications about the benefits of openness in science,[25] the astronomy community is optimistic that Rubin’s abundant data and broad data access policies have the potential to further the “democratization”[16] of the field, meaning that “first-rate discoveries” no longer depend upon “privileged access” but can be made by anyone with scientific “talent” across a wide range of research areas, realizing untapped human potential and releasing a flood of science. But whether this actually happens remains to be seen.[26,27] After all, results have been mixed thus far for ambitious large-scale projects generating vast quantities of data that are expected to serve wide swaths of scientific communities. For example, the foretold medical revolution that was to follow the unraveling of the human genome has not fully materialized,[28] while the Ocean Observatories Initiative has been forthright about the challenges of providing continuous and reliable data.[29] Operating from the understanding that there is not a deterministic relationship between the availability of data and the reaping of scientific rewards, we argue that the moral economy emerging around abundant scientific data is just as consequential and worthy of attention as Rubin's advanced technical objects—for the outcomes have important implications for science policy and practice across many fields in the age of the “data deluge.”[30] Some of the most important decisions for scientific communities concern not simply access to large datasets, but also the distribution of decision-making power, resources, labor, and expertise necessary to shape and process such datasets.[12] Taking advantage of data abundance requires not just investment in machines, but investment in the forms of social organization and human infrastructure[31] that will ensure the broadest possible benefits are reaped.

In this article we discuss three things. First, we highlight some of the actions the Rubin LSST community has taken to intentionally produce a moral economy in which the benefits of abundant data can be broadly distributed across scientific questions and communities. Second, we discuss continuing concerns over how Rubin LSST might nonetheless differentially impact the scientific community, and nascent efforts to address those issues. Finally, we close by making several recommendations about what scientists, scholars of science and technology studies, and scientific policy-makers should be watching for as Rubin LSST unfolds over the next decade so that we may develop policies and infrastructures that further democratize science.

## Organizing for breadth

One of the most exciting things about Rubin LSST is the creation of a single dataset that can concurrently be used to answer a dizzyingly wide array of astronomical questions, from unlocking the cosmological mysteries of dark energy to searching for extraterrestrial life to detecting asteroids that might one day strike Earth, and nearly everything in between. The survey can be used to answer so many different types of questions because it will capture objects near and far across the entire southern sky, including planetary bodies in our own solar system and galaxies at the furthest reaches of the universe near the beginning of time. It may be tempting to consider this breadth of utility as purely a function of how large and comprehensive LSST’s images are—simply a result of the sheer amount of information that can be captured by a digital camera the size of a car. However, LSST’s ability to serve many scientific use cases is not just a technical accomplishment, it is also an organizational one that requires new configurations for negotiation, collaboration, and coalition-building across numerous constituencies with different objectives and needs.[32]

Prior surveys, such as the Sloan Digital Sky Survey (SDSS),[33] have typically determined their observing strategy with input from a select group of scientists involved in building the instrument and their collaborators. Although it is typical for survey data to be made public following a proprietary period, those data are often designed to optimize for the scientific questions that concern a group of insiders. The approach to Rubin LSST is different. Recall that the observatory will create an image of the night sky by stitching together a patchwork of smaller images—and then re-observe each patch hundreds of times over the course of a decade to track changes over multiple time-scales. This requires that observations occur on a predictable schedule known as the survey’s “cadence.” Determining this schedule involves an endless set of tradeoffs among competing demands.[34] Rubin LSST seeks to serve a broad range of scientific questions, but every adjustment to the cadence makes it easier to answer certain scientific questions than others. For example, images taken in rapid succession are good for detecting fast transients like the collision of two dense stars exploding into kilonovae, but more spacing is conducive to observing phenomena that change on longer timescales, like tidal disruption events in which a star is pulled apart as it passes near a supermassive black hole.

To navigate such tradeoffs, Rubin’s approach to the survey strategy has been pluralistic, involving as many members of the community as possible. They first tried developing a single authoritative living document laying out a strategy for the observing schedule that could be updated as time went on, based on community input. Over the years, the project expanded well beyond a single paper and now hundreds of contributions—including white papers, research notes, reports, and over 30 peer-reviewed papers—form a corpus of science-driven recommendations that are iteratively synthesized into continuously updated survey strategy plans.

To support the integration of many perspectives on multiple areas of astronomical science, the survey strategy team developed a complex infrastructure to gather and synthesize perspectives from across the astrophysics community. The core was a piece of simulation software and a metric analysis framework with which astronomers could test their proposed uses of LSST data and demonstrate how particular configurations of the observing cadence would affect their science in concrete, measurable ways.[35] To enable engagement with the simulation and metric analysis software, the Rubin Observatory has developed tutorials and documentation, held trainings and made experts on the software available in office hours, incentivized contributions through the organization of special journal issues, and held workshops that brought together researchers from disparate astronomical sub-specialties in order to develop collaborative recommendations for the cadence rather than competitively submitting separate proposals that addressed their own interests. This work is ongoing, and overseen by the Survey Cadence Optimization Committee, itself composed primarily of members of the scientific community who are explicitly directed to avoid advocacy for any particular area of astrophysics in favor of making decisions that optimize across a range of scientific areas. While a complete accounting of the rules and procedures used to develop the survey cadence are beyond the scope of this paper, extensive documentation can be found in published papers and archival web documents related to the cadence design.[34–41] The design of the survey strategy for LSST can be seen as a unique exercise in scientific diplomacy integrated across all elements of the Rubin ecosystem, from the Observatory leadership to the broad community of users. Such efforts exemplify how the mandate for open access to abundant data is triggering a shift to more horizontal and pluralistic modes of organizing, such that scientific rewards may be broadly distributed across a wide range of research interests.

But organizing to advocate for broad scientific research areas that encompass the work of many scientists may have knock-on effects as well. For example, could the idiosyncratic requirements of niche research questions—the kinds of specifications that might be included in funding proposals for individual telescope time—get superseded by collective advocacy efforts? In Rubin, advocacy for particular areas of science has largely fallen to eight formal Science Collaborations,[36] groups of a couple hundred to well over a thousand scientists. As data from the Rubin Observatory start to become available, the Science Collaborations are transitioning from advocating for their science areas to producing research, some of which will be collectively executed. Even those Science Collaborations representing fields that historically have not been organized around large-scale team science, such as the Solar System science community, are starting to produce research findings through large collaborative structures.[42] While the trend toward large-scale collaborations may prove productive for scientific knowledge and open up opportunities for authorship, such arrangements may not be advantageous for all scholars in the long run.

Of particular concern is the impact on Chileans in the host country of the Rubin Observatory. Although collaboration is usually portrayed as desirable and laudable, Lehuedé[43] offers a “less romantic” perspective when it comes to the centrality of collaboration in data-intensive astronomy. Lehuedé[43] argues that such collaboration “reproduces the hierarchies brought about by coloniality” (p. 433) by making local Chilean interests subservient to the Global North through a recurring emphasis on increased productivity, an erosion of local ties in the pursuit of global ones, and a subordination of locally relevant research questions to those formulated by data producers. Indeed, Rubin LSST obviates a mechanism that was historically put in place to offset global asymmetries—the guarantee that astronomers at Chilean institutions would be allocated 10 percent of observing time on internationally-run telescopes in the country. Such set-asides for scientists in countries hosting international telescopes have been used in efforts to counter extractive “scientific colonialism” and nurture a “home-grown” astronomy community[44] (p. 140). But because this kind of agreement is obsolete for survey facilities that run a predetermined observing schedule, global asymmetries must be addressed differently in a project like Rubin LSST. Chilean astronomers instead negotiated for representation in the observatory decision-making process, including the design of the observing schedule, and for full access to all of Rubin’s proprietary data products. This puts astronomers in Chile on equal footing with U.S.-based astronomers in terms of data access. However, it is not mere *access* to astronomy data, but the *exclusivity* of access that has been credited with helping to grow and strengthen the Chilean astronomy community in recent decades. As Barandiaran[45] has shown, the 10 percent policy meant that astronomers in Chile faced a less competitive process for securing observing time: while some telescope facilities in Chile receive requests that exceed available observing time by a factor of 4-6, the 10 percent set aside for astronomers from Chilean institutions was oversubscribed by a factor of only two. Chilean universities used these favorable odds to make an argument that the country was an attractive place to do astronomy during a period of rapid growth when several new astronomy departments were founded, the number of astronomers in the country increased two-fold, and the number of astronomy graduate students jumped eight-fold.[45] Thus, although exclusivity is usually associated with a concentration of power, it can also be wielded for its redistribution. But there is no room for such exclusivity in Rubin’s moral economy. As such, organizing for breadth in the era of data abundance does not solve all the problems of relationality and reciprocity in globalized science, it raises new variations on old questions.

Another population of concern is early career scholars, as some evidence suggests that when team size increases in a field, junior scientists become less likely to find funding, secure tenure, or stay in the academy.[46] Leadership of the Rubin Science Collaborations are aware of these risks and have taken steps to mitigate them. Some of these measures include putting junior scientists into high-visibility positions, creating affinity groups focused on the interests of early career researchers, directing funds to support early career involvement in workshops and conferences, and providing mentorship training. Yet the efficacy of these efforts remains to be seen.

In other words, the outcomes of organizing for breadth—of developing the survey cadence with input from many scientists across many different areas of astronomy and astrophysics—are not foretold. It may preclude more niche areas of research, but it may spawn a wealth of science across many different areas of astronomy and astrophysics; it may produce relationships that exacerbate global asymmetries, but it may occasion new forms of mutuality; it may produce rigid structures that constrain opportunities for junior researchers, but those same structures, enacted with intention, may elevate their careers. Thus, the outcomes of Rubin’s experimentation with policies, practices, and arrangements for designing and producing big data should be closely watched, not in the least because similar shifts are occurring across large-scale data production and analysis projects in many disciplines.

## Producing accessibility and usability

Across fields, many wonder whether scientific communities are poised to take advantage of the era of data abundance.[47] Rubin LSST is no different. As we have described, years of planning and negotiation have gone into making Rubin survey data applicable to a broad range of scientists and scientific questions. But now that images are finally being produced by the telescope, many people involved in the decades of preparation leading up to this point are concerned with another question: is the astronomy community prepared for Rubin data?

We have heard astronomers express concern that the computational complexity of working with such voluminous data means only the most well-funded institutions with ample computational resources will get to reap the survey’s full potential. We have also heard worries that the lack of proprietary periods for individual scientists and teams could turn science into a race that further marginalizes investigators with fewer postdocs and graduate students to help them turn around results quickly.

These concerns are even more vexing and pressing now that efforts to broaden participation in the academy have been all but banned in the United States, caught up in the federal government’s (circa 2025) dragnet that is targeting and suppressing efforts to promote diversity, equity, and inclusion. We believe it is crucial for the scientific community to not abandon those goals, and to find ways to broaden participation in science even without federal support. We see in Rubin LSST an opportunity to address these issues from another, complementary angle. Broadening participation in science is often viewed in terms of a metaphorical “pipeline,” and solutions are aimed at moving people along this pipeline toward greater opportunities and benefits. But we can also flip this pipeline metaphor around, and consider how we deliver opportunities to people where they are via the design of infrastructure. After all, one of the core insights from social studies of science and technology is that knowledge infrastructures are politics by other means; their configurations afford and enable certain realities to emerge while foreclosing and constraining other possible realities.[48] This means the design of infrastructure can be seen as an occasion for envisioning and shaping the social worlds we want to live in.

If the widest possible constituency is to make use of the Rubin survey to do cutting edge science—which should be an aim given that the $800 million cost of the observatory’s construction was borne by the American taxpayer—we must consider how its supporting infrastructure can be configured to attain that goal. The survey is not a finite ‘pie’ that must be divided; the same data can be used many times for many purposes—and not just for answering novel scientific questions but also for educational purposes. What tools and structures should be put in place to ensure it is not just the universities with the healthiest endowments, the campuses with the biggest supercomputers, the labs with the largest armies of postdocs that get to publish

top-tier research with Rubin LSST and use it to train the next generation of scientists? We know that neither resources nor demographics are homogeneously distributed across the American system of higher education.[49] For example, low-income Pell Grant recipients are concentrated at less selective universities (which also tend to have fewer resources), while selective universities (which tend to have more resources) disproportionately enroll White and Asian students.[49] EPSCoR jurisdictions—those states and territories that receive a disproportionately small percentage of NSF funding—include only 22 percent of the employed population but they host 50 percent of Historically Black Colleges and Universities, 29 percent of Hispanic Serving Institutions, and 68 percent of Tribal Colleges and Universities.[50] This means that making Rubin survey data not just available but accessible and usable to researchers at varied types of institutions—more selective and less selective, well-resourced and under-resourced, rural and urban—will help to ensure that the benefits of this public investment in science are well distributed across the diverse population of the U.S.[27]

The federally-funded Rubin project is already doing a number of things toward this end. For example, the Rubin Observatory’s Community Science Team—a group responsible for supporting all users of Rubin’s LSST data products and services—had astrophysics postdocs and research scientists conduct focus groups among beta users of the Rubin data portal and interview faculty at teaching-focused universities to learn about how institutional context affects their research practices. The observatory has developed a portal with three different ways of accessing Rubin data to accommodate different types of users with a range of computational resources at their disposal. There is an application programming interface (API) for power users with established data analysis workflows that integrate external services, but also a programmatic notebook interface that allows for remote manipulation and analysis using the observatory’s computing resources, and even a web browser-based graphical user interface (GUI) that doesn’t require computer programming at all.

Still, taking full advantage of the vast Rubin datasets will require research groups and communities to build additional software pipelines customized to the data processing and analysis needs of different types of research questions. There is a movement to develop such pipelines as open community resources so that it is not just groups with the capacity to write their own software that can fully take advantage of Rubin’s scientific riches. But long-standing hierarchical distinctions in the field elevate what is deemed to be scientific work over technical work, and preparations for big data sky surveys—such as the development of shared software—are seen as a form of “service” work that is distinct from the work of producing “science” once the survey is underway.[51,52] Against that backdrop, the people and organizations developing Rubin LSST are looking for new ways to support, reward, and elevate the status of that crucial preparatory work. For example, LSST Discovery Alliance is the focal point for privately-funded programs that provide access to tools, training, and collaborative networks needed by the community of researchers who will be working with LSST data. Those efforts have included hiring professional software engineers to develop open access analysis pipelines, creating research scientist roles for astrophysicists who specialize in software development, giving postdocs who develop software an extra year of funding, and providing honoraria for people contributing to white papers and workshops informing software design. To be sure, such efforts do not address the full range of conditions that affect scientists’ ability to make use of Rubin’s large, complex datasets. For example, open access software only goes so far if one does not have the computing resources necessary to run it[53] and is typically imbricated with commercial platforms (e.g. cloud storage and version control tools) that further enable and constrain what scientists can do with their data.[54,55] Thus, while these nascent models of organization and incentivization are intended to make the observatory’s data, software, and infrastructure as accessible and usable as possible, it remains to be seen whether they will succeed in advancing the democratization of science.

## Keeping an eye on this eye into the universe

In the context of planetary science, Vertesi[56] has shown that differences in organizational models for scientific practice have profound effects on the shape of scientific knowledge. As such, efforts to organize for breadth and produce accessibility in Rubin LSST deserve close attention. In closing this article, we summarize some of the sociotechnical phenomena and questions we should be paying attention to over the next ten years as the Rubin LSST survey unfolds.

First, as scientific findings from Rubin data start rolling out, we should follow not just what scientific discoveries are being produced, but also who is producing them. Are scientists from varied institutions, geographies, and career stages able to leverage this enormous, broadly accessible, complex source of data? Second, and equally importantly, whatever the answer is to that first question, we should try to understand why it is so. How are the policies, practices, and infrastructures surrounding Rubin data implicated in either spreading or concentrating opportunity? Third, we should draw lessons from Rubin’s organizational experiments for the moral economy of science in an era of data abundance more generally. Many scientific fields are undergoing similar transformations in terms of the availability of data, the transition to open practices, the centrality of software, and the importance of large-scale scientific infrastructure. People and organizations grappling with the shifting moral economy that accompanies these changes may very well learn from the questions, concerns, and approaches currently being considered in the context of big data sky surveys.

## Acknowledgements:

A.T., W.S., F.B.B., J.D., J.H., E.L., J.L.S. and L.C.T. were supported through the LSST-DA Catalyst Fellowship project; this publication was thus made possible through the support of grant no. 62192 from the John Templeton Foundation to LSST Discovery Alliance. The opinions expressed in this publication are those of the authors and do not necessarily reflect the views of the John Templeton Foundation. We acknowledge funding by: the LSST Discovery Alliance (grant no. 2022-62192-SSR-Tanweer to A.T., grant no. 2023-62192-CM-02-Bianco to F.B.B., grant nos. 2022-62192-SSR-Diesner and 2024-62192-SSR-DiesnerTUM to J.D., grant no. 2023-62192-SSR-Holbrook to J.H., grant no. 2022-62192-SSR-Leahey to E.L. and grant no. 022-62192-SSR AMD_Trautvetter to L.C.T.) and the Simons Foundation (grant no. 1018465 to K.V.J.). J.H.K. was co-funded by the European Union (MSCA EDUCADO, GA 101119830, and Widening Participation, ExGal-Twin, GA 101158446). Views and opinions expressed are however those of the author(s) only and do not necessarily reflect those of their employers, nor of the European Union; neither the European Union nor the granting authority can be held responsible for them. J.H.K. acknowledges grant no. PID2022-136505NB-I00, funded by MCIN/AEI/10.13039/501100011033 and EU, ERDF.